# Nucleation-Layer-Free Polycrystalline Diamond Membranes for High-Quality Heterointegration

Chenyu Wang[1,†], Xuanyu Zhou[1,†], Luke Suter[2], Zubaida Younus[1], Quanxi Jia[1], Matthias Muehle[2], Jung-Hun Seo[1,*]

[1]Department of Materials Design and Innovation, University at Buffalo, The State University of New York, Buffalo, NY 14260

[2]Fraunhofer USA Inc., Center Midwest, East Lansing, MI 48824, USA

[†] These authors contributed equally to this work.

[*] Correspondence: Jung-Hun Seo (junghuns@buffalo.edu, ORCID: 0000-0002-5039-2503)

## Abstract

Heterogeneous integration of polycrystalline diamond (PCD) is limited by the fine-grained, defect-rich nucleation layer at the film–substrate interface. This study examines how progressive etching of the nucleation side of freestanding PCD membranes (PCDms) affects the grain structure exposed for bonding and the electrical properties of the resulting heterointerfaces. Boron-doped PCDms are released from their growth substrates and inverted to provide direct access to the nucleation side. Plasma etching progressively exposes larger cross sections of the diamond grains and reduces the relative contribution of $sp^2$-bonded carbon. After 5 min of etching, the mean lateral grain size reaches approximately 1.16 μm, comparable to that at the growth surface. Despite the reduction in membrane thickness, the sheet resistance remains comparable to that of the unetched control, while the Ti/Au contact resistance decreases by nearly half. As a proof of concept, Si/PCDm heterojunctions fabricated on PCDms etched for 5 min exhibit higher current magnitudes at negative bias and weaker frequency dispersion in capacitance than those formed on unetched membranes. This PCDm-based approach decouples diamond nucleation from heterointerface formation, providing a practical route toward high-quality heterointegration of polycrystalline diamond for advanced electronic applications.

# 1. Introduction

Polycrystalline diamond (PCD) has emerged as a promising material for advanced electronic and mechanical applications. Its high thermal conductivity, wide bandgap, exceptional hardness, high elastic modulus, and chemical inertness make it well suited for use in heat sinks, sensors, detectors, and high-power electronic devices [1-4]. Compared with single-crystal diamond (SCD), PCD can be grown over larger areas at lower cost, and its properties can be tailored through grain boundary and surface engineering [3, 5]. PCD is therefore particularly attractive for wafer-scale integration and flexible electronics, where the size, cost, and crystallographic orientation of available SCD substrates can constrain device design. Despite these advantages, direct growth of PCD on a device substrate offers limited control over the grain size at the buried interface. During chemical vapor deposition, diamond nuclei coalesce to form a fine-grained layer on the substrate [1, 6]. As favorably oriented grains outgrow their neighbors, a columnar microstructure develops in which the mean lateral grain size increases with distance from the substrate [1, 7]. The fine-grained nucleation layer remains at the film–substrate interface even as the film thickens. This layer typically contains a higher density of grain boundaries and a greater fraction of $sp^2$-bonded carbon than the growth surface [3]. The fine-grained nucleation layer can impede heat flow through the film, and defects in this layer may hinder charge transport across a bonded interface [1, 8]. Several groups have investigated the removal of the buried nucleation layer. Lv et al. removed the entire Si growth substrate and progressively etched the nucleation side of self-supporting PCD discs. After 5 h of etching, the disc thickness had decreased from 145.2 to approximately 112.8 μm [9]. Anaya et al. etched the nucleation side of thin nanocrystalline diamond films through windows in the Si substrate, leaving the films anchored to the surrounding Si frame [10]. Neither study examined charge transport across a semiconductor junction formed on the etched nucleation side of a transferable PCD membrane. Our recently developed freestanding, transferable PCD membranes (PCDms) offer a promising solution to these limitations [4]. Once released from the growth substrate, the membranes can be readily inverted and transfer-printed onto a temporary carrier, leaving the nucleation side exposed. Membrane release and transfer decouple diamond nucleation from heterojunction formation. The exposed surface can thus be etched to a selected depth before bonding to a second semiconductor. When the nucleation surface of an as-released PCDm is bonded to another semiconductor, defects in the nucleation layer may trap carriers and impede charge transport across the heterojunction. Plasma etching removes this fine-grained layer and exposes larger cross sections of the columnar grains for bonding. The electrical implications of this change in grain structure, however, are less straightforward, as the role of grain boundaries in charge transport depends on doping and surface termination. Li et al. found that local surface conductivity in hydrogenated, undoped diamond was higher across grain boundaries than within individual grains [11]. In oxygen-terminated, boron-doped PCD, Wilson et al. attributed variations in local conductivity to differences in boron uptake among grains [12]. These local measurements leave open how nucleation-side etching affects the sheet and contact resistances of boron-doped PCDms. A further question is whether removing the defect-rich nucleation layer before bonding reduces charge trapping at the heterojunction.

Here, we use a flip-and-etch process to tailor the bonding surface of boron-doped PCDms. We track changes in membrane thickness, surface grain size, and carbon bonding with etching time and assess how removal of the nucleation layer affects electrical transport. After 5 min of inductively coupled plasma reactive ion etching (ICP-RIE), the mean lateral grain size at the etched surface reaches 1.16 μm, comparable to that at the growth surface. Despite the decrease in membrane thickness from 3.25 to approximately 2.4 μm, the sheet resistance remains comparable to that of the unetched control, while the Ti/Au contact resistance decreases from approximately 21 to 11 Ω. As a proof of concept, we compare p-Si/p-PCDm heterojunctions formed on etched and unetched membranes. Capacitance measurements indicate an approximately 15-fold reduction in the estimated effective interface trap density for junctions formed on the etched surface.

## 2. Experiment

**Figure 1(a)** illustrates the flip-and-etch process used to remove the fine-grained nucleation layer from PCDm. Boron-doped PCD films were grown by microwave plasma-enhanced chemical vapor deposition (MPECVD) on Si(100) wafers coated with a sacrificial $SiO_2$ layer (**Figure 1(a)(i)**). The film growth procedure is outlined in the Experimental Section and described in detail elsewhere [2-4]. The sacrificial $SiO_2$ layer was removed by wet etching in hydrofluoric acid (HF) (**Figure 1(a)(ii)**), releasing the PCD films as freestanding membranes (PCDms) (**Figure 1(a)(iii)**). Until pickup, the released membranes remained weakly attached to the underlying Si wafers through van der Waals interactions. Throughout this work, the terms top and bottom refer to the growth and nucleation sides of the original film, respectively, regardless of membrane orientation. After the PCDms were rinsed with deionized (DI) water and dried, a polydimethylsiloxane (PDMS) stamp was used to pick up each membrane by its as-grown (top) surface. To flip the membrane, a second PDMS stamp was brought into contact with the exposed nucleation (bottom) surface and used to lift the membrane off the first stamp. The inverted PCDm was then transfer-printed onto an SU-8-coated Si carrier, leaving the as-grown surface in contact with the SU-8 layer and the nucleation surface exposed for etching (**Figure 1(a)(iv)**). Inductively coupled plasma reactive ion etching (ICP-RIE) was then performed on the exposed nucleation side (**Figure 1(a)(v)–(vi)**) to expose progressively deeper cross sections of the film from the nucleation side. A separate PCDm was used for each etching time (2, 4, 5, and 6 min), and a fifth PCDm served as the unetched control (0 min). The photographs in **Figure 1(b)** compare **(i)** the as-grown top surface with **(ii)** the bottom surface after 6 min of etching. In the etching time series, each sample is identified by its ICP-RIE duration. For comparisons among the three surface conditions, the samples are designated Top-PCDm (as-grown top surface), Bottom-PCDm (unetched bottom surface), and Etched-PCDm (bottom surface etched for 5 min).

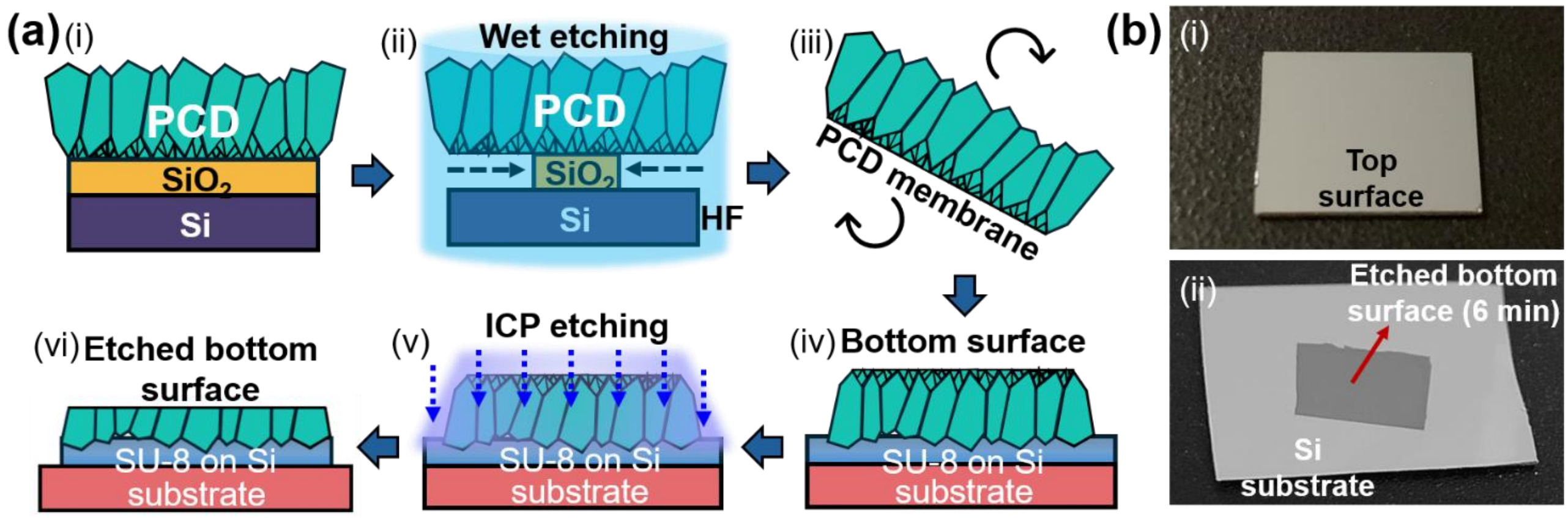

**Figure 1. Flip-and-etch processing of freestanding PCDms. (a)** Selective HF etching of the sacrificial $SiO_2$ layer releases the boron-doped diamond film from the Si substrate (i, ii). The freestanding PCDm is inverted (iii) and transfer-printed onto an SU-8-coated Si carrier substrate with the nucleation surface facing up (iv). Inductively coupled plasma reactive ion etching of the exposed surface (v) removes the fine-grained nucleation layer and exposes wider cross sections of the columnar grains (vi). **(b)** Photographs of (i) the as-grown top surface and (ii) the etched nucleation surface after transfer to a Si carrier substrate.

## 3. Results and Discussion

**Figure 2(a)** shows the $\theta$–$2\theta$ X-ray diffraction (XRD) pattern of Etched-PCDm after 5 min of plasma etching on the nucleation side. The reflections at $2\theta \approx 44^\circ$, $75^\circ$, and $91^\circ$ correspond to the (111), (220), and (311) planes of cubic diamond, respectively [4, 13]. The strong peak near $69^\circ$ is the Si(400) reflection from the carrier. The weaker feature near $33\,^\circ$ coincides with the position of the nominally forbidden Si(200) reflection, which can arise from multiple diffraction [14]. The intensity ratio of the (111) to (220) reflections was approximately 4:1, consistent with the ratios previously observed for Top-PCDm and Bottom-PCDm [4]. The positions of all three diamond reflections agree closely with the reference values for bulk diamond [13], suggesting that the average out-of-plane lattice strain in Etched-PCDm is small. The full width at half maximum (FWHM) of the (111) reflection was 0.20º for Etched-PCDm, compared with 0.19º for Top-PCDm and 0.23º for Bottom-PCDm. The absence of appreciable broadening relative to Bottom-PCDm further suggests that the membrane retained its overall crystallinity after removal of the nucleation layer.

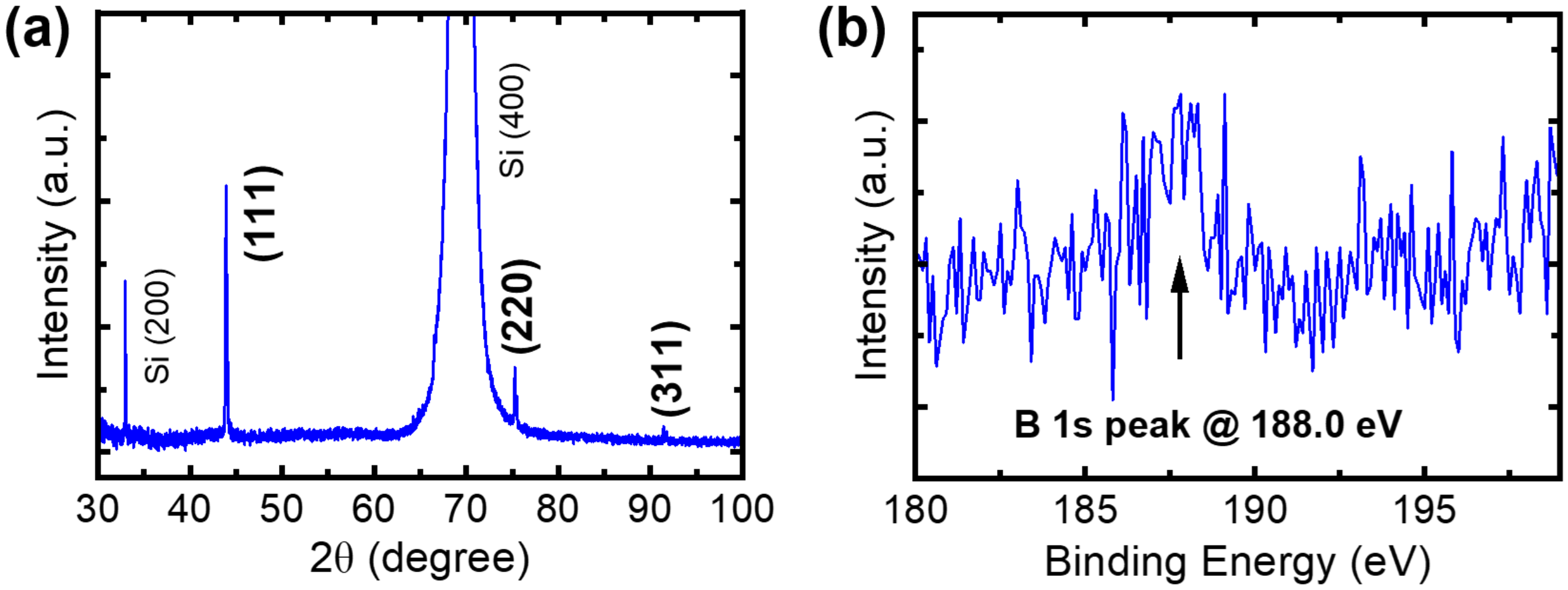

**Figure 2. X-ray characterization of a PCDm after 5 min of nucleation-side etching. (a)** θ–2θ X-ray diffraction pattern showing the (111), (220), and (311) reflections of cubic diamond. The Si reflections originate from the carrier. **(b)** High-resolution X-ray photoelectron spectrum of the $B_{1s}$ region. The arrow marks a weak feature at 188.0 eV consistent with B 1s emission

In our previous study, a diffraction peak near 2θ = 52º in Top-PCDm was attributed to crystalline boron carbide ($B_xC$) [4]. No corresponding peak was resolved in either the previously reported XRD pattern of Bottom-PCDm or the present pattern of Etched-PCDm. X-ray photoelectron spectroscopy (XPS) was used to probe for boron near the newly exposed surface. The spectrum of Etched-PCDm (**Figure 2(b)**) shows a weak feature near 188 eV consistent with a $B_{1s}$ signal. Our earlier measurements resolved a $B_{1s}$ signal at this energy for Top-PCDm but not for Bottom-PCDm [4]. These observations suggest that the etched surface contains boron, although its lattice occupancy and spatial distribution remain undetermined.

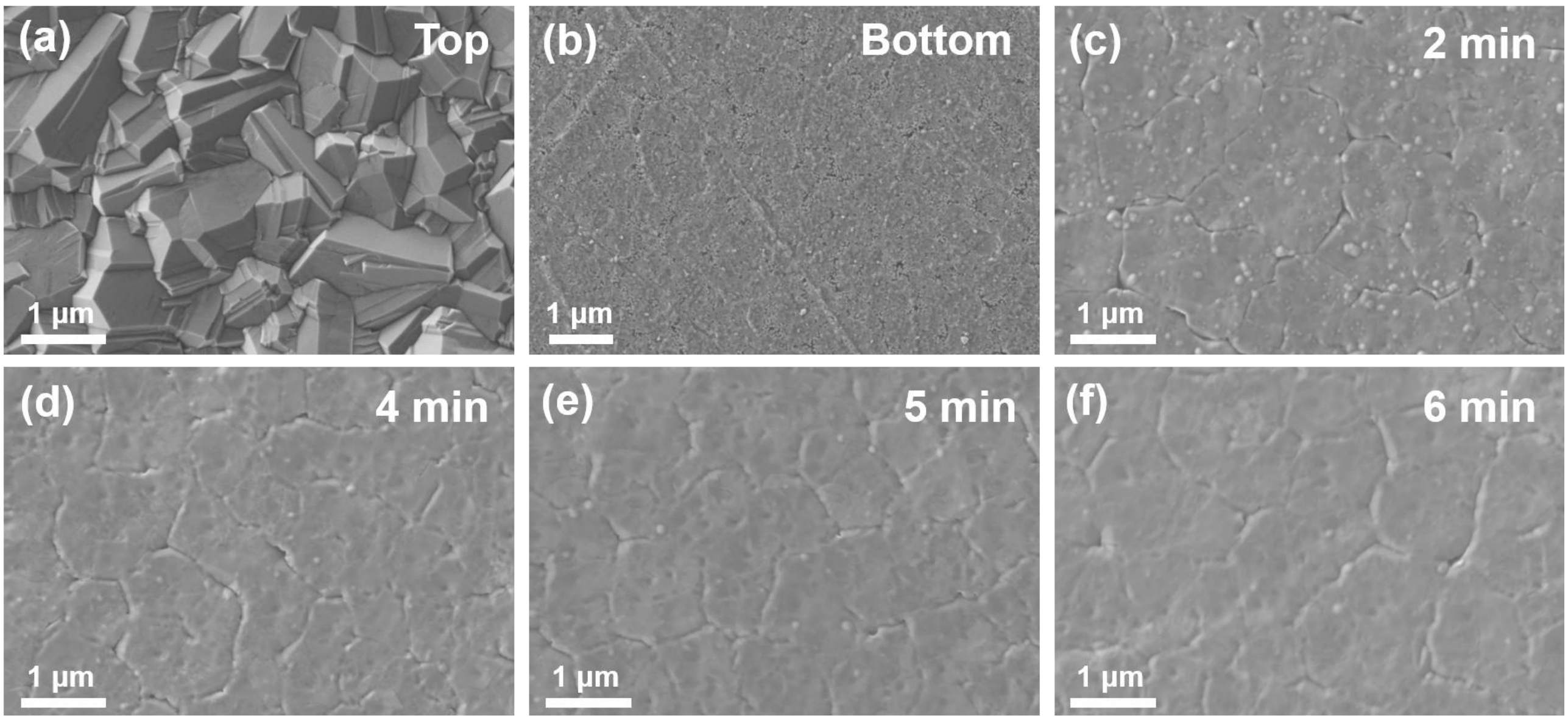

**Figure 3. Evolution of PCDm surface morphology during nucleation-side etching.** Plan-view scanning electron micrographs of **(a)** the as-grown top surface (Top-PCDm), **(b)** the unetched nucleation surface (Bottom-PCDm), and **(c–f)** the nucleation surfaces after 2, 4, 5, and 6 min of ICP-RIE, respectively. After 5 and 6 min, the exposed grains have polygonal outlines and show less faceting than those on the as-grown surface. All scale bars represent 1 μm.

The scanning electron microscopy (SEM) images in **Figure 3** compare the as-grown top surface of PCDms with the nucleation surface at different etching times. The as-grown top surface exhibits well-defined facets and distinct grain boundaries (**Figure 3(a)**). The unetched nucleation surface, which formed in contact with the sacrificial $SiO_2$ layer, appears smoother and has a fine granular texture with barely discernible grain boundaries (**Figure 3(b)**). After 2 min of etching, grain boundaries become visible, along with small, rounded features on the exposed grains (**Figure 3(c)**). The emergence of these boundaries is consistent with the removal of the most structurally disordered portion of the nucleation layer, which is likely rich in amorphous carbon. By 4 min, fewer rounded features are visible, and the boundaries more clearly delineate the individual grains (**Figure 3(d)**). After 5 and 6 min, the exposed grains have well-defined polygonal outlines and show less faceting than those on the as-grown top surface (**Figures 3(e)** and **3(f)**). These observations are consistent with the mushroom-like shape of the columnar grains, which widen toward the growth surface during deposition [4]. Etching from the nucleation side thus exposes progressively wider cross sections of these grains.

**Figure 4(a)** compares the lateral grain size distributions measured on the nucleation side after 2, 4, 5, and 6 min of etching with that of the as-grown top surface. Grain sizes were measured from multiple plan-view SEM images for each condition. As shown in **Figure 4(b)**, the mean lateral grain size increased from 765 nm at 2 min to 885 nm at 4 min, by which time approximately 20% of the original membrane thickness had been removed. At 5 min, the mean lateral grain size reached 1,165 nm, nearly matching that of the as-grown top surface (1,175 nm). Extending the etch to 6 min increased the mean by only 5 nm to 1,170 nm, suggesting the onset of saturation at approximately 5 min. The PCDm thickness decreased approximately linearly from 3.25 μm before etching to 2.27 μm after 6 min of etching (**Figure 4(b)**). After etching for 5 min, the membrane was approximately 2.4 μm thick, and its exposed surface had a mean grain size comparable to that of the growth surface but showed less faceting. Because further etching reduced the PCDm thickness with little change in the exposed grain size, we selected an etching time of 5 min for subsequent experiments.

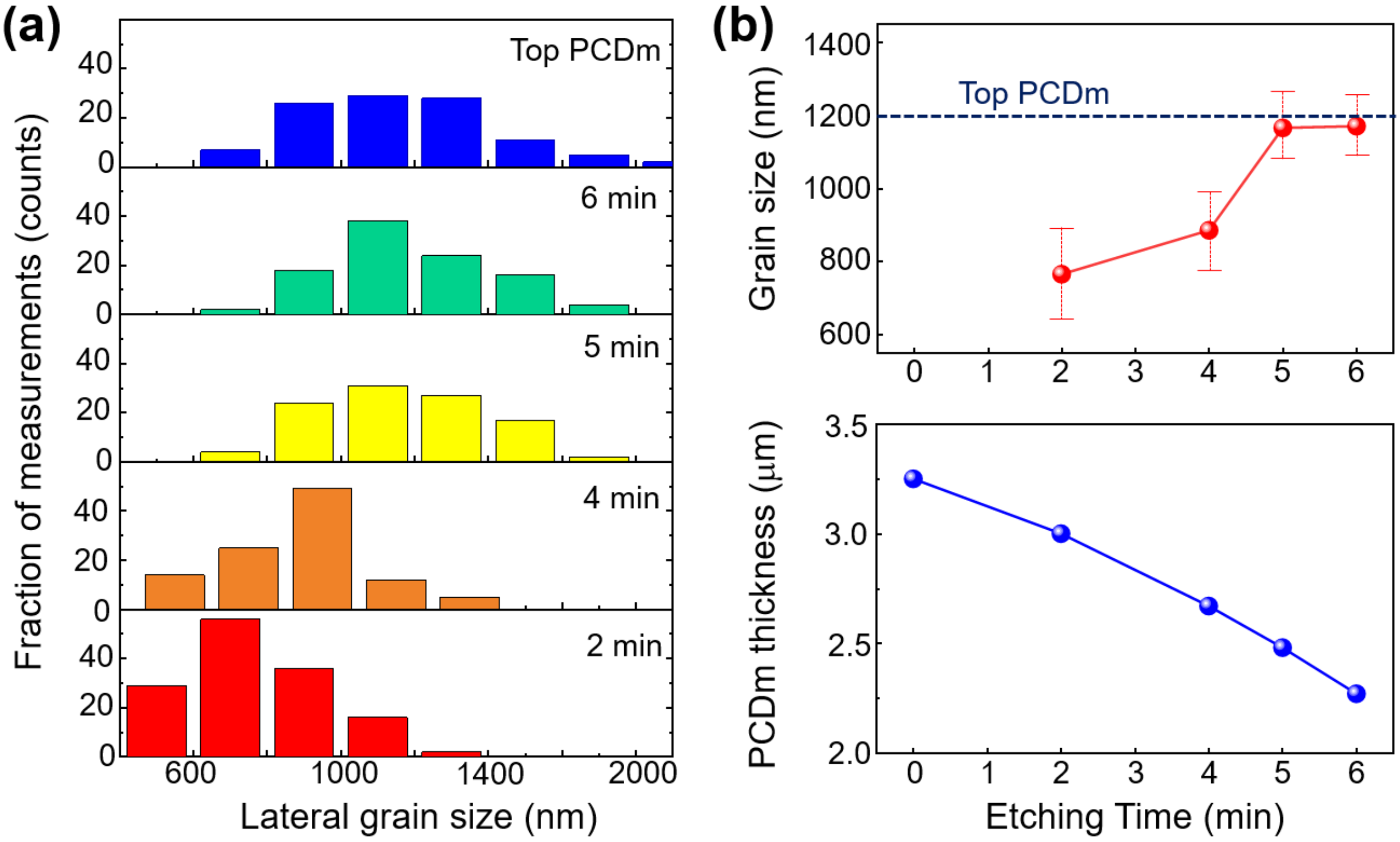

**Figure 4. Effect of nucleation-side etching on lateral grain size and membrane thickness. (a)** Lateral grain size distributions obtained from plan-view scanning electron micrographs of the as-grown top surface and the nucleation surfaces etched for 2, 4, 5, and 6 min. **(b)** Mean lateral grain size at the etched surface (upper panel) and remaining PCDm thickness (lower panel) as functions of etching time. The dashed line marks the mean grain size of the as-grown top surface. The mean grain size reaches approximately 1.16 μm at 5 min and changes little by 6 min.

The fine-grained nucleation layer contains a high density of grain boundaries, where $sp^2$-bonded carbon can accumulate during diamond growth [1]. To investigate how the morphological evolution observed in **Figures 3** and **4** affects carbon bonding, Raman spectroscopy was performed using a 514 nm excitation laser. The Raman spectra of Bottom-PCDm, PCDms etched for 2, 4, 5, and 6 min, and Top-PCDm are presented in Figure S1 of the Supporting Information. All spectra exhibit a characteristic diamond peak near 1332 $cm^{-1}$ and a broad feature between 1450 and 1600 $cm^{-1}$ that includes the G band associated with $sp^2$-bonded carbon near 1550 $cm^{-1}$ [4]. Resonant excitation of $\pi$ states at visible wavelengths makes Raman spectroscopy particularly sensitive to $sp^2$-bonded carbon, even at relatively low concentrations [15]. Accordingly, the intensity ratio of the G band to the diamond peak ($I_{\mathrm{G}}/I_{\mathrm{Dia}}$) was used to evaluate the relative contribution of $sp^2$-bonded carbon as a function of etching time [1, 3]. As shown in Figure 5, $I_{\mathrm{G}}/I_{\mathrm{Dia}}$ decreased from approximately 0.55 for Bottom-PCDm to 0.41 after 2 min and 0.31 after 5 min of etching. The first 2 min of etching removed approximately 0.2 μm of the membrane (**Figure 4(b)**) yet accounted for nearly 60% of the total decrease in $I_{\mathrm{G}}/I_{\mathrm{Dia}}$ observed over 5 min. This initial decrease coincided with the emergence of distinct grain boundaries in the SEM images (**Figure 3(c)**), suggesting that the highly disordered region closest to the original growth interface contributed disproportionately to the $sp^2$ Raman signal. With further etching from 2 to 5 min, the mean lateral grain size at the exposed surface increased from 765 to 1,165 nm (**Figure 4(b)**). For grains of similar geometry, the total grain boundary length per unit area decreases with increasing lateral grain size. Consequently, the progressive exposure of wider cross sections of the columnar grains reduces the relative contribution of grain boundary regions, where $sp^2$-bonded carbon is preferentially incorporated [16]. This geometric effect may partially account for the more gradual decrease in $I_G/I_{Dia}$ as etching progresses into the columnar region of the membrane. After 6 min of etching, the ratio reached approximately 0.29, approaching that of Top-PCDm (0.28).

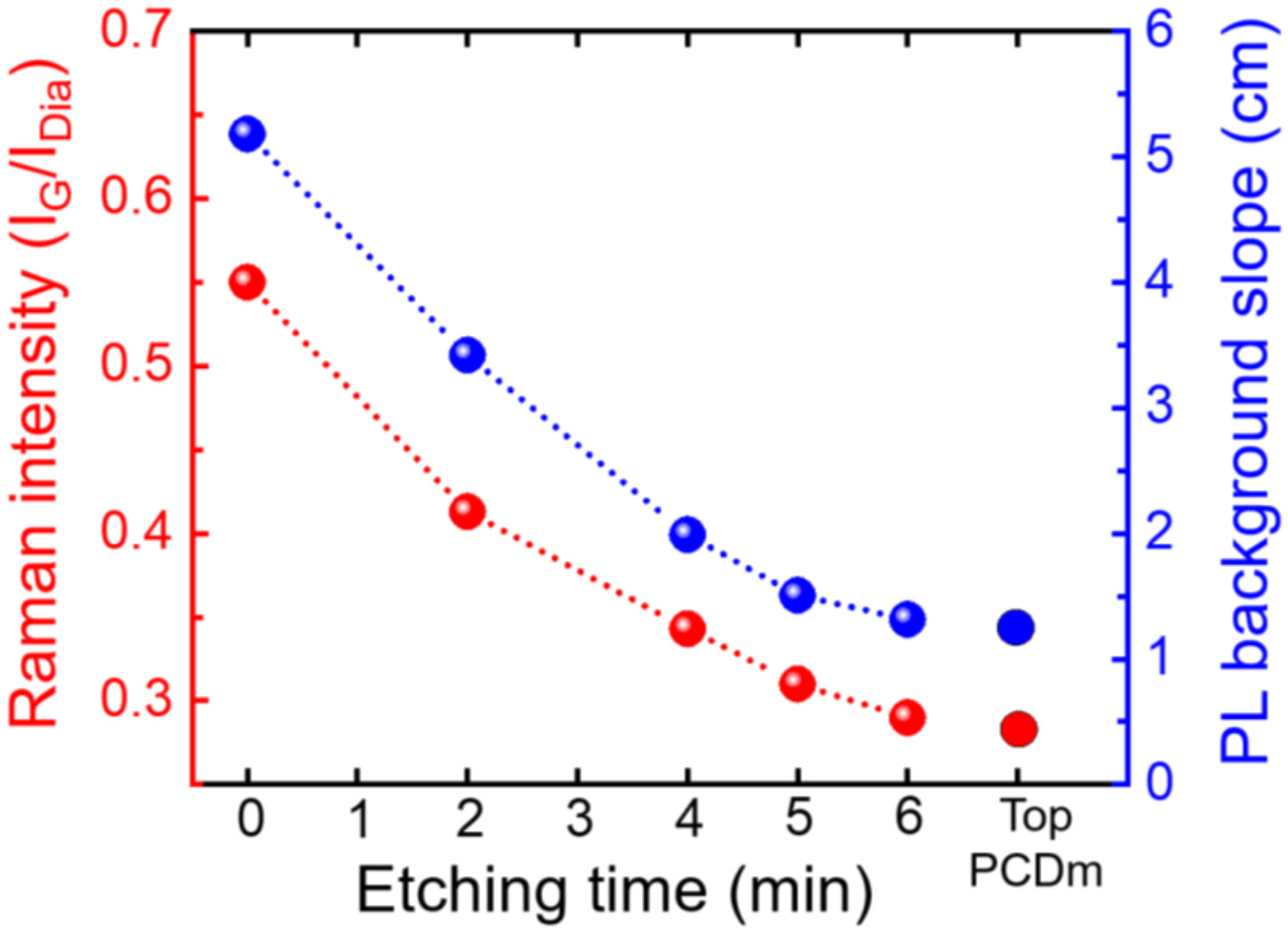

**Figure 5. Raman and photoluminescence signatures of nucleation-side etching.** The ratio of the G-band intensity to the diamond Raman peak intensity ($I_G/I_{Dia}$, red, left axis) and the photoluminescence (PL) background slope (blue, right axis) both decrease with etching time. Spectra were acquired with 514 nm excitation. The points at 0 min and at far right denote Bottom-PCDm and Top-PCDm, respectively. Dotted lines guide the eye.

The slope of the photoluminescence (PL) background exhibited a similar dependence on etching time (**Figure 5**). In hydrogenated amorphous carbon, hydrogen passivates dangling bonds that would otherwise act as nonradiative recombination centers, thereby increasing the PL efficiency [17]. In polycrystalline diamond, hydrogen is preferentially incorporated at structurally disordered grain boundaries, where a greater density of unsaturated carbon bonds is available for hydrogen termination [16]. Indeed, de Obaldía et al. demonstrated through secondary ion mass spectrometry (SIMS) that the hydrogen concentration in PCD films decreases with increasing distance from the growth substrate, consistent with the evolution of the grain structure during diamond growth [16]. In the present study, the PL background slope decreased by approximately 70% after 5 min of etching and approached that of Top-PCDm after 6 min. The concurrent decreases in the PL background slope and relative G-band intensity are consistent with a reduced contribution from disordered grain-boundary regions, possibly including hydrogenated carbon.

Collectively, the SEM and Raman analyses demonstrate that controlled nucleation-side etching enables simultaneous modification of the grain morphology and carbon bonding characteristics of PCDms. After 5 min of etching, Etched-PCDm exhibited a mean lateral grain size comparable to that of Top-PCDm but less surface faceting. The $I_{\mathrm{G}}/I_{\mathrm{Dia}}$ ratio was approximately 44% lower than that of Bottom-PCDm. These results highlight the advantage of the flip-and-etch approach in exposing a diamond surface with large grains and a reduced contribution from nondiamond carbon, providing a favorable surface for subsequent device fabrication and heterogeneous integration.

In CVD diamond, electronic states associated with structural defects and nondiamond carbon at grain boundaries can contribute to optical absorption below the fundamental absorption edge [18, 19]. To examine how the microstructural changes observed in **Figures 3–5** affect this response, we compared the UV–vis spectrum of Etched-PCDm with the previously reported spectra of Top-PCDm and Bottom-PCDm [4]. The measurements were performed on suspended regions of the membranes, with the surface of interest facing the incident beam. As shown in **Figure 6(a)**, the apparent absorption coefficient of Etched-PCDm lies between those of Top-PCDm and Bottom-PCDm at longer wavelengths. As the wavelength decreases, the coefficient for Etched-PCDm rises more steeply and eventually exceeds those of both reference samples. The crossover indicates that etching changes the spectral shape, which in turn influences the slope and intercept of the Tauc plot.

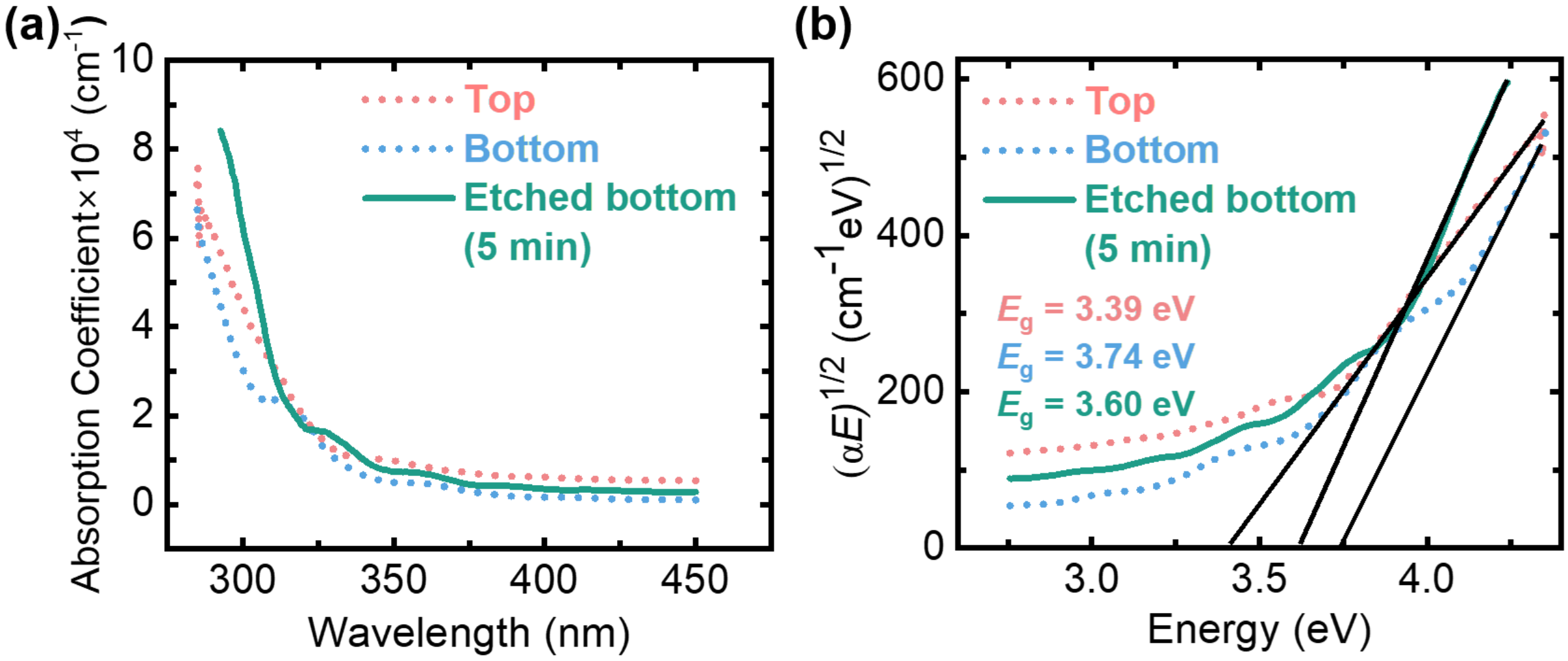

**Figure 6. Sub-bandgap optical absorption in PCDms. (a)** Apparent absorption coefficient (α) as a function of wavelength for light incident on the as-grown top surface (Top-PCDm), the unetched nucleation surface (Bottom-PCDm), or the nucleation surface etched for 5 min (Etched-PCDm). **(b)** Corresponding Tauc plots of $(\alpha E)^{1/2}$ versus photon energy E. Linear extrapolation (black lines) gives Tauc intercepts of 3.39 eV for Top-PCDm, 3.74 eV for Bottom-PCDm, and 3.60 eV for Etched-PCDm.

To compare the three spectra, we plotted $(\alpha h\nu)^{1/2}$ as a function of photon energy ($h\nu$), where $\alpha$ denotes the apparent absorption coefficient in **Figure 6(a)**. Linear extrapolation to the energy axis yielded a Tauc intercept ($E_g$) of 3.60 eV for Etched-PCDm (**Figure 6(b)**), between the values reported for Top-PCDm (3.39 eV) and Bottom-PCDm (3.74 eV) [4]. The spectral range shown lies below the fundamental indirect gap of single crystal diamond (~ 5.47 eV) [3, 20]. We therefore use $E_g$ to characterize the sub-bandgap optical response of the membranes [21]. The apparent O $_{1s}$ energy-loss onset of Etched-PCDm (3.62 eV) also fell between the two reference values (**Figure S2** in the Supporting Information). The two techniques thus yielded the same ordering. Their numerical agreement for Etched-PCDm alone does not establish that they probe the same electronic transition. After 5 min of etching, the mean lateral grain size and relative G-band intensity approached those of Top-PCDm (**Figures 4 and 5**), yet the two membranes showed different sub-bandgap spectra. The Raman intensity ratio reflects the relative contributions of different carbon bonding environments. Optical absorption also depends on the energy distribution of defect states and the strengths of the transitions involving those states [20, 21]. In addition, the optical beam traverses the membrane, and differences in surface morphology can affect the measured spectra through wavelength-dependent scattering [22, 23]. These factors may explain why exposing larger grain cross sections on the nucleation side does not fully reproduce the optical response measured from the growth side.

**Figure 7** compares the sheet and contact resistances of Top-PCDm, Bottom-PCDm, and Etched-PCDm measured using the transfer length method (TLM). All three samples were annealed at 650 °C in $N_2$ under identical conditions. The sheet resistances of Top-PCDm, Bottom-PCDm, and Etched-PCDm were approximately 67, 58, and 55 Ω/□, respectively. The lower sheet resistance of Bottom-PCDm compared with Top-PCDm is consistent with our previous observations on unetched PCDms [4]. Notably, Etched-PCDm retained a sheet resistance comparable to that of Bottom-PCDm despite the reduction in membrane thickness from 3.25 to approximately 2.4 μm after 5 min of etching (**Figure 4(b)**). As discussed earlier, nucleation-side etching progressively exposes larger cross sections of the columnar grains (**Figures 3 and 4**) and reduces the relative contribution of $sp^2$-bonded carbon (**Figure 5**). Although $sp^2$-bonded carbon at grain boundaries can provide additional conductive pathways, its contribution to electrical transport depends strongly on the connectivity of the $sp^2$-rich regions [24]. Grain boundaries can also impede hole transport through carrier scattering and trapping, depending on the boron doping level [19, 25]. May et al. reported that microcrystalline diamond films exhibited higher electrical conductance than their nanocrystalline counterparts at comparable boron concentrations [26]. They attributed this difference in part to a larger fraction of electrically active boron in the coarser-grained films. In our PCDms, the removal of the fine-grained nucleation layer resulted in a reduced contribution of $sp^2$-bonded carbon while largely preserving the sheet conductance. The comparable sheet resistances suggest that substantial lateral conduction is retained in the remaining boron-doped PCDm after the fine-grained region is removed.

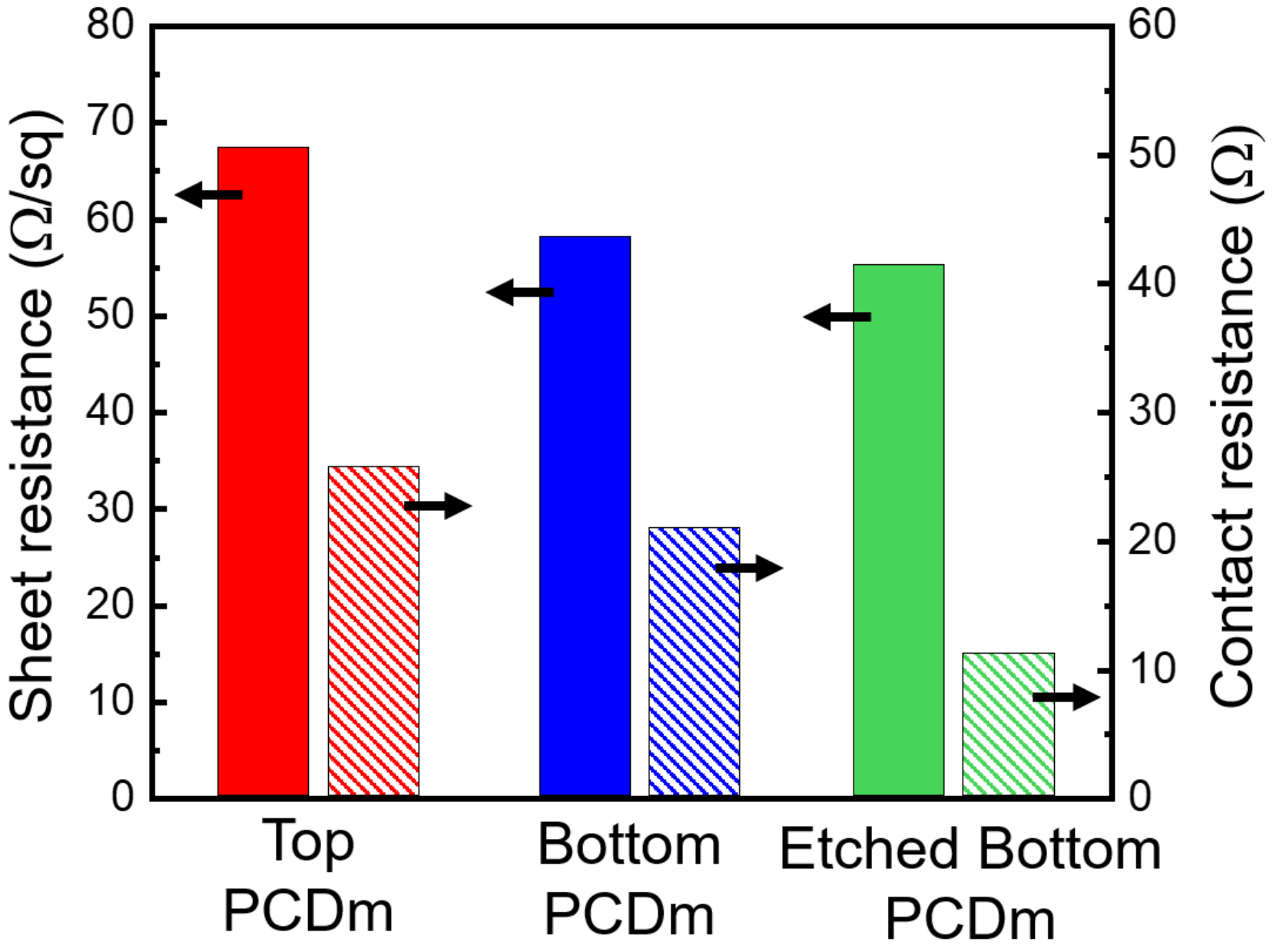

**Figure 7**. **Sheet and contact resistances of boron-doped PCDms.** Solid bars indicate sheet resistance (left axis) and hatched bars indicate Ti/Au contact resistance (right axis) for Top-PCDm, Bottom-PCDm, and Etched-PCDm. Both resistances were extracted using the transfer length method after annealing at 650 °C in $N_2$. After 5 min of nucleation-side etching, the contact resistance decreased from approximately 21 to 11 Ω, while the sheet resistance changed from 58 to 55 Ω/□.

The contact resistances of Top-PCDm, Bottom-PCDm, and Etched-PCDm were approximately 26, 21, and 11 Ω, respectively. The contact resistance extracted by TLM depends on the electrical properties of the metal/diamond interface, the resistance of the metal electrode, and the distribution of current beneath the contact [27]. The higher contact resistance of Top-PCDm may be attributed, in part, to the highly faceted morphology of the as-grown surface. The steep facets and deep valleys between adjacent grains can hinder uniform metal deposition, resulting in poor step coverage and local discontinuities in the Ti/Au metallization. Such discontinuities can restrict lateral current flow within the metal electrode and reduce the effective area available for current injection, leading to current crowding and increased contact resistance. Although Bottom-PCDm exhibits a relatively smooth surface that favors more uniform metal coverage, its contact resistance remains nearly twice that of Etched-PCDm. This difference suggests that the electrical properties of the nucleation layer also play an important role in determining the contact resistance. Using scanning spreading resistance microscopy, Tsigkourakos et al. demonstrated that undoped diamond seeds remained nonconductive even after growth in a boron-rich environment and substantially increased the resistance across the nucleation interface [8]. Similarly, Tang and Aslam demonstrated that introducing a 0.2 μm heavily boron-doped diamond layer beneath Ti contacts on lightly doped PCD reduced the specific contact resistivity by a factor of three [28]. These studies highlight the importance of the local electrical properties of diamond immediately beneath the metal contacts. In our PCDms, removing poorly conducting regions associated with the nucleation layer could facilitate current injection into the underlying boron-doped diamond grains while having little effect on lateral transport through the PCDm. Overall, the flip-and-etch process enables the preparation of a PCDm surface with a grain size comparable to that of the as-grown surface and substantially reduced faceting. The simultaneous preservation of lateral electrical conduction and reduction in contact resistance make Etched-PCDm particularly attractive for subsequent device fabrication and heterogeneous integration with other semiconductors.

As a proof of concept, p-Si/p-PCDm heterojunctions were fabricated by transfer-printing p-type Si membranes onto the nucleation side of boron-doped PCDms. The preparation and transfer-printing procedures for Si membranes have been described elsewhere [23, 29]. Details of the heterojunction fabrication process are provided in the Experimental Section and **Figure S3**. Two types of PCDm surfaces were investigated, namely, the unetched nucleation surface (Bottom-PCDm) and the surface exposed after 5 min of ICP-RIE (Etched-PCDm). The Si membranes used in both groups had a boron concentration of $1{\sim}3 \text{ x } 10^{18}$ $cm^{-3}$. The p-Si/p-PCDm heterojunction was selected to investigate the influence of the nucleation layer on carrier transport across the bonded interface, with holes serving as the majority carriers in both semiconductors. The relatively high acceptor concentration in the Si membranes is expected to limit the extent of depletion on the Si side for a given degree of band bending. Even in an isotype heterojunction, the valence-band offset and interfacial band bending can give rise to a potential barrier to hole transport. Uehigashi et al. previously reported rectifying I–V characteristics in $p^+$-Si/p-diamond heterojunctions fabricated by surface-activated bonding [30]. The present configuration therefore provides a means of investigating how the removal of the fine-grained nucleation layer influences the bias dependence of carrier transport and the extent of charge trapping at the Si/PCDm interface. **Figure 8(a)** compares the current-voltage (I-V) characteristics of the p-Si/p-PCDm heterojunctions fabricated on the etched and unetched surfaces. At -4 V, the current magnitude was on the order of $10^{-8}$ A for the heterojunctions formed on Bottom-PCDm and $10^{-5}$ A for those formed on Etched-PCDm, representing an increase of approximately three orders of magnitude. At +4 V, both groups exhibited currents on the order of $10^{-5}$ A. The substantially greater increase in current at negative bias resulted in a more symmetric I-V response following nucleation layer removal, suggesting a change in the bias-dependent transport characteristics of the heterojunctions. To assess the contribution of the metal/PCDm contacts independently of the heterojunction, two-terminal I-V measurements were performed between metal electrodes fabricated on each PCDm surface (**Figure 8(b)**). The substantially steeper I-V slope near zero bias observed for Etched-PCDm indicates a lower differential resistance across the metal contacts and the intervening PCDm. This observation is qualitatively consistent with the TLM results obtained after 5 min of etching (**Figure 7**), which revealed a substantial reduction in contact resistance with relatively little change in sheet resistance. Improved carrier injection at the metal/PCDm contacts may therefore contribute to the higher current observed in the heterojunctions fabricated on Etched-PCDm.

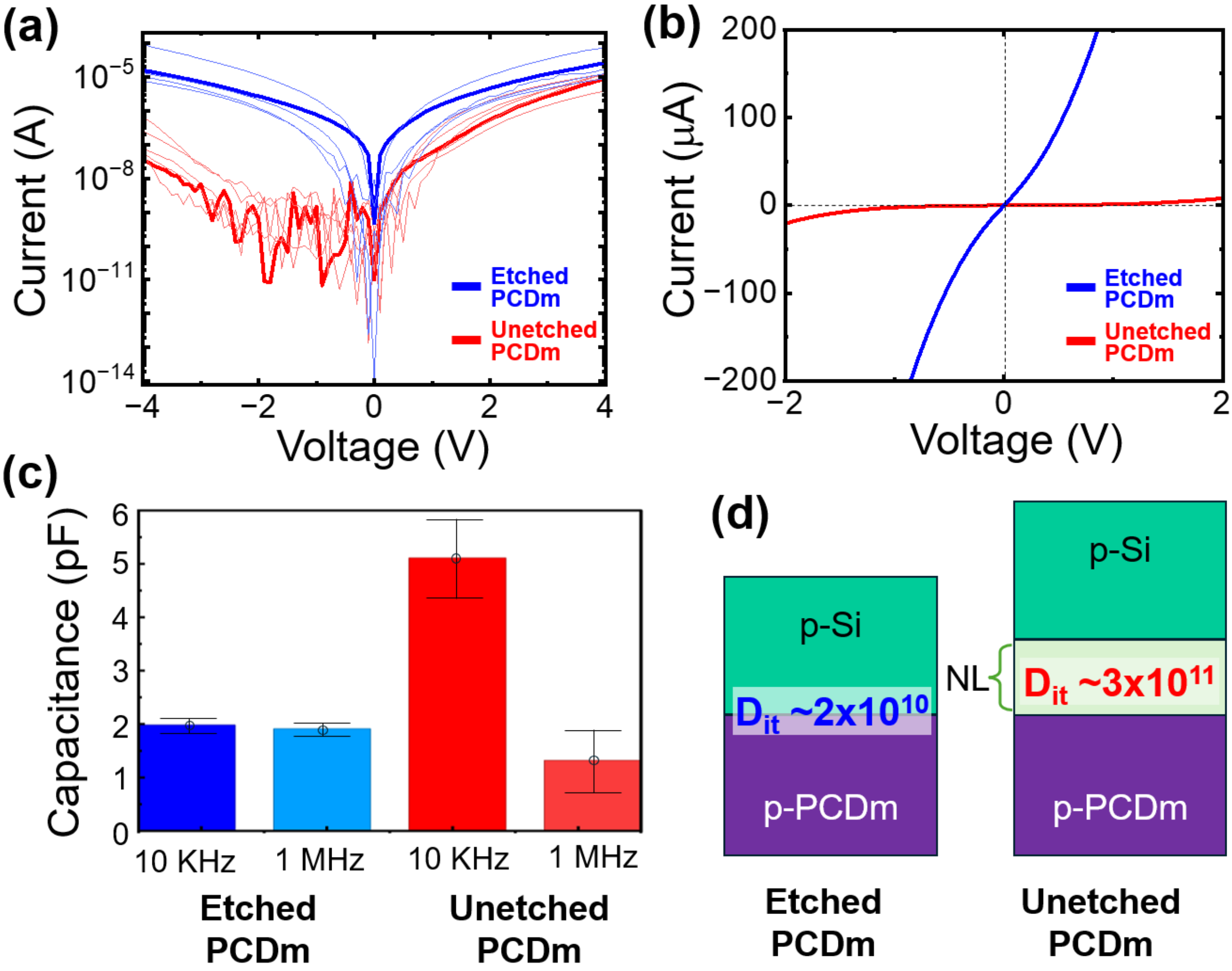

**Figure 8. Effect of nucleation layer removal on Si/PCDm heterojunctions. (a)** Semilogarithmic plots of current magnitude versus voltage for junctions formed on etched (blue) and unetched (red) nucleation surfaces. **(b)** Two-terminal I–V characteristics measured between pairs of Au electrodes on the PCDms. **(c)** Mean zero-bias junction capacitance at 10 kHz and 1 MHz. Junctions on etched PCDms show less frequency dispersion. **(d)** Cross-sectional schematics of the junctions without (left) and with (right) the nucleation layer (NL). The mean effective interface trap density ($D_{it}$) was estimated from the difference between the low- and high-frequency capacitances. The estimate decreased from approximately $3 \times 10^{11}$ $cm^{-2}$ $eV^{-1}$ for unetched PCDms to $2 \times 10^{10}$ $cm^{-2}$ $eV^{-1}$ for etched PCDms, a 15-times reduction.

To further investigate the influence of interfacial charging on carrier transport, the zero-bias capacitances of the p-Si/p-PCDm heterojunctions were extracted from capacitance-voltage (C-V) measurements performed at 10 kHz and 1 MHz (**Figure 8(c)**). As the measurement frequency increased from 10 kHz to 1 MHz, the mean capacitance of the heterojunctions formed on Bottom-PCDm decreased substantially from approximately 5.1 to 1.3 pF, whereas that of the heterojunctions formed on Etched-PCDm remained nearly constant at approximately 2.0 pF. Interestingly, the unetched heterojunctions exhibited a higher mean capacitance at 10 kHz but a lower mean capacitance at 1 MHz than the etched heterojunctions. This reversal suggests an additional low-frequency contribution to the measured capacitance associated with the nucleation layer. Similar frequency-dependent capacitance characteristics have been reported by Nishida et al. for bonded p-Si/n-4H-SiC heterojunctions and attributed to the finite response time of interface states [31]. At relatively low frequencies, electrically active interface states can capture and emit carriers in response to the applied AC signal, contributing to the measured junction capacitance. At higher frequencies, interface states with sufficiently long time constants are unable to follow the AC signal, thereby reducing their contribution to the measured capacitance. Such localized charge exchange can increase the low-frequency capacitance without requiring net carrier transport across the heterojunction. The substantially weaker frequency dispersion observed in the heterojunctions formed on Etched-PCDm is therefore consistent with a reduced contribution from electrically active interface states within the frequency range investigated.

In addition to their frequency-dependent charge response, interface states can influence carrier transport by modifying the local electrostatic potential and band bending at the heterointerface [30, 32]. In the unetched heterojunctions, charge accumulated within the defect-rich nucleation layer may contribute to the formation of an additional potential barrier to hole transport. If this barrier preferentially suppresses hole injection under negative bias, reduced interfacial charge trapping following nucleation layer removal could partially account for the substantial increase in current observed at negative bias in **Figure 8(a)**. Although the change in barrier height cannot be established from the zero-bias capacitance measurements alone, the combined I-V and C-V characteristics are consistent with reduced interfacial trapping and enhanced electrical conduction following plasma etching.

To further assess the electrical quality of the heterointerface, the effective interface trap density ($D_{it}$) was estimated using the high–low frequency capacitance approximation in Equation (1) [33],

$$D_{\text{it}}(V) \approx [C_{10\text{ kHz}}(V) - C_{1\text{ MHz}}(V)]/(qA) \quad \textbf{(1)}$$

where $C_{10\text{ kHz}}$ and $C_{1\text{ MHz}}$ are the capacitances measured at the same DC bias, $q$ is the elementary charge, and $A$ is the heterojunction area. This approximation assumes that the depletion capacitance is relatively insensitive to the measurement frequency. Because series resistance and other frequency-dependent losses may also contribute to the measured capacitance dispersion, the extracted values are interpreted as comparative estimates of the effective interface trap density. As illustrated in **Figure 8(d)**, the average $D_{it}$ across all measured devices decreased from approximately $3 \text{ x } 10^{11}$ $cm^{-2}$ $eV^{-1}$ for the heterojunctions formed on Bottom-PCDm to $2 \text{ x } 10^{10}$ $cm^{-2}$ $eV^{-1}$ for those formed on Etched-PCDm, corresponding to a 15-fold reduction. The reduction in the estimated $D_{it}$ is consistent with the exposure of larger diamond grain cross sections (**Figures 3 and 4**) and the reduced relative contribution of $sp^2$-bonded carbon (**Figure 5**) following plasma etching. The fine-grained nucleation layer contains a high density of grain boundaries that may introduce electrically active defects at the bonded interface. By exposing a coarser-grained region of the membrane, the flip-and-etch process may reduce the density of grain boundaries intersecting the heterointerface, thereby reducing the number of sites available for charge trapping. These results demonstrate that the ability to select the bonding surface independently of diamond nucleation provides a practical route toward high-quality heterogeneous integration of PCDms with other semiconductors.

# 4. Conclusion

In this study, a flip-and-etch strategy was developed to engineer the bonding surface of freestanding PCDms through controlled removal of the fine-grained nucleation layer. Releasing and inverting the PCDms provided direct access to the originally buried nucleation surface, enabling the progressive exposure of larger cross sections of the columnar diamond grains through plasma etching. The etched surface exhibited less faceting than the growth surface at a comparable mean lateral grain size. The G-band intensity relative to the diamond peak was lower on the etched surface than on the unetched nucleation surface. Despite the reduction in membrane thickness, the etched PCDms maintained a sheet resistance comparable to that of the unetched PCDms and exhibited substantially lower metal/PCDm contact resistance. As a proof of concept, Si/PCDm heterojunctions were fabricated to evaluate the influence of nucleation layer removal on the electrical properties of the bonded interface. Heterojunctions formed on the etched PCDms exhibited enhanced electrical conduction, weaker frequency dispersion in junction capacitance, and a substantially lower estimated interface trap density. These findings highlight the importance of controlling the grain structure and chemical bonding of the diamond surface prior to heterogeneous integration. By decoupling diamond nucleation from heterointerface formation, the flip-and-etch strategy enables the selection of a coarser-grained region of the membrane as the bonding surface, providing a practical route toward high-quality heterointegration of polycrystalline diamond with dissimilar semiconductors for advanced electronic and optoelectronic applications.

# 5. Methods Section

## *PCD Membrane Fabrication and Plasma Etching*

Boron-doped polycrystalline diamond (PCD) films were grown on Si(100) wafers coated with a sacrificial $SiO_2$ layer using microwave plasma-enhanced chemical vapor deposition (MPECVD).

Details of the substrate preparation and diamond growth conditions have been reported previously [2- 4]. Following standard cleaning procedures, the PCD films were treated with a piranha solution consisting of sulfuric acid ($H_2SO_4$) and hydrogen peroxide ($H_2O_2$) in a volume ratio of 3:1. The sacrificial $SiO_2$ layer was subsequently removed by wet etching in hydrofluoric acid (HF, 49%), releasing the PCD films as freestanding PCD membranes (PCDms). After rinsing with deionized (DI) water and drying, each PCDm was picked up from the growth substrate using a polydimethylsiloxane (PDMS) stamp. A second PDMS stamp was brought into contact with the exposed nucleation surface to retrieve the membrane from the first stamp, thereby inverting its orientation. The inverted PCDm was subsequently transfer-printed onto an SU-8-coated Si carrier with the as-grown surface facing the SU-8 layer and the nucleation surface exposed for plasma etching (**Figure 1(a)**). Inductively coupled plasma reactive ion etching (ICP-RIE) was performed using a Trion Technology Oracle III system with an $O_2/CF_4$ gas mixture at a ratio of 5:1. Separate PCDms were etched for 2, 4, 5, and 6 min, and an unetched PCDm served as the control. The as-grown top surface and the unetched nucleation surface are designated Top-PCDm and Bottom-PCDm, respectively. Etched-PCDm refers to the PCDm etched for 5 min on the nucleation side.

### ***Structural and Morphological Characterization***

The crystallographic properties of the PCDms were characterized using a PANalytical X’Pert PRO X-ray diffractometer equipped with a Cu $K\alpha$ radiation source in the $\theta$-$2\theta$ configuration. The diffraction peak positions and full widths at half maximum (FWHMs) were analyzed to evaluate changes in crystallographic properties following plasma etching. Surface morphologies were examined using field-emission scanning electron microscopy (FE-SEM, Carl Zeiss AURIGA). Lateral grain size distributions and mean grain sizes were determined by analyzing multiple plan-view SEM images for each etching condition. The thicknesses of the PCDms before and after plasma etching were measured using a surface profilometer.

### ***Raman Spectroscopy and X-ray Photoelectron Spectroscopy***

Raman spectra were acquired using a Renishaw inVia Raman microscope equipped with a 514 nm excitation laser and a diffraction grating of 1200 lines $mm^{-1}$. The intensity ratio of the G band near 1550 $cm^{-1}$ to the diamond Raman peak near 1332 $cm^{-1}$ was used to evaluate the relative contribution of $sp^2$-bonded carbon. The slope of the photoluminescence (PL) background was also extracted to assess relative changes in hydrogen-related luminescence with etching time. X-ray photoelectron spectroscopy (XPS) was performed using a Kratos AXIS Ultra spectrometer equipped with a monochromatic Al Kα radiation source (1486.6 eV) and an X-ray spot size of 0.7 x 0.4 $mm^2$. High-resolution B $_{1s}$ spectra were acquired to examine the presence of boron near the PCDm surfaces. The apparent energy-loss onset was determined from the inelastic energy-loss region on the higher-binding-energy side of the O $_{1s}$ core-level peak following the procedure described by Nichols et al. [34]. A Shirley background was used to establish the baseline, and the linear portion of the leading edge of the energy-loss feature was extrapolated to the baseline to locate the onset. The apparent energy loss was measured relative to the O $_{1s}$ peak position.

### ***Optical Characterization***

Ultraviolet–visible (UV–vis) spectroscopy was performed using a Cary 7000 spectrophotometer (Agilent Technologies). A PCDm measuring approximately 10 mm x 6 mm was partially attached to a Si supporting substrate, leaving most of the membrane suspended. The sample was mounted with the surface of interest facing the incident beam, which was confined entirely to the suspended region to minimize optical interference from the supporting substrate. Wavelength-dependent transmittance and reflectance spectra were measured directly. The sub-bandgap optical response was evaluated using Tauc analysis. The linear portion of each Tauc plot was extrapolated to the photon energy axis to determine the Tauc intercept. The previously reported optical spectra of Top-PCDm and Bottom-PCDm were included for comparison with Etched-PCDm.

### ***Sheet and Contact Resistance Measurements***

The sheet and contact resistances of Top-PCDm, Bottom-PCDm, and Etched-PCDm were characterized using the transfer length method (TLM). Ti/Au (10/150 nm) contact patterns with varying electrode spacings were fabricated on the respective PCDm surfaces. Following metallization, all three samples were annealed under identical conditions at 650 $^{o}$C in an $N_2$ atmosphere. During annealing, the PCDms were supported on separate substrates without an SU-8 adhesive layer. Current-voltage (I-V) characteristics were measured using a Keithley 4200-SCS semiconductor parameter analyzer over a voltage range of -0.5 to +0.5 V. The total resistance between adjacent electrodes was determined from the linear region of the I-V characteristics. The sheet and contact resistances were subsequently extracted from the slope and vertical intercept of the linear fit of total resistance as a function of electrode spacing, respectively.

### ***Fabrication of p-Si/p-PCDm Heterojunctions***

**Figure S3(a)** illustrates the fabrication of p-Si/p-PCDm heterojunctions. After overnight etching of the sacrificial $SiO_2$ layer in HF, the released boron-doped PCDms were flip-transferred onto SU-8-coated Si carriers and baked on a hot plate at 120 $^{o}$C for 3 min to promote adhesion. The exposed nucleation surface was either etched by $O_2/CF_4$ ICP-RIE for 5 min or left unetched as a control. Freestanding p-type Si membranes with a boron concentration of 1–3 x $10^{18}$ $cm^{-3}$ were obtained from silicon-on-insulator (SOI) wafers by selectively removing the buried $SiO_2$ layer through HF wet etching. The released Si membranes were retrieved using a PDMS stamp and transfer-printed onto the exposed surfaces of the etched and unetched PCDms (**Figure S3(a)(i–ii)**). No adhesive or dielectric interlayer was intentionally introduced at the Si/PCDm interface. The SU-8 layer was confined beneath the PCDm and served to secure the membrane to the Si supporting substrate. A two-step photolithography and metallization process was employed to define the heterojunctions and electrical contacts. Following the first photolithography step, Au electrodes were formed on the Si membranes by metal deposition and lift-off. The patterned Au electrodes subsequently served as etch masks during inductively coupled plasma etching of the exposed Si, resulting in self-aligned Au/Si structures on the PCDms (**Figure S3(a)(iii)**). A second photolithography, Au deposition, and lift-off sequence was performed to form electrical contacts directly on the exposed PCDm surfaces (**Figure S3(a)(iv)**). The completed devices (**Figure S3(b) and (c)**) were annealed at 250 ºC for 5 min. I-V characteristics were measured across the Si/PCDm heterojunctions and between pairs of Au electrodes on the PCDms. C-V measurements were performed at 10 kHz and 1 MHz. At each frequency, the zero-bias capacitance was averaged across devices in each group.

## Supporting Information

Additional supporting information can be found online in the Supporting Information section.

## Acknowledgements

This work is supported by the Fraunhofer Program Affiliate Cooperation for Knowledge Transfer (PACT) program. This work is partially supported by the National Science Foundation under Award No. ECCS-2231026.

## Conflict of Interest

The authors declare no conflicts of interest

## Data Availability Statement

The data that support the findings of this study are available from the corresponding author upon reasonable request.

## Table of Contents

Releasing a polycrystalline diamond film from its growth substrate exposes the fine grains that would otherwise form the bonding surface. Plasma etching reveals larger grains while preserving electrical conduction along the membrane. The etched membranes exhibit lower metal contact resistance and a lower estimated density of interface traps when bonded to silicon.